\documentclass[12pt]{article}
\usepackage{amsmath,amssymb,exscale,cancel}
\usepackage{slashed}

\usepackage{amsmath}
\usepackage{graphicx}
\usepackage{epsfig}
\usepackage{multicol}
\usepackage{color}
\usepackage{mathrsfs}
\usepackage{blindtext}
 \usepackage{fancyhdr}
\usepackage{hyperref}
\usepackage{cite}
\usepackage{mathtools}

\usepackage{floatrow}

\usepackage{graphicx}
\usepackage{sidecap}

\usepackage[latin1]{inputenc} 

\usepackage{multicol}  
 
 \usepackage{titlesec}
 
 \usepackage{rotating,slashed,xcolor,amsfonts,expdlist,charter}

\numberwithin{equation}{section}

\usepackage{xcolor}
\usepackage{sectsty}

\usepackage{mdframed}
\usepackage{titletoc}

\numberwithin{equation}{section}

\usepackage{xcolor}
\usepackage{sectsty}

\usepackage{mdframed}
\usepackage{titletoc}

\definecolor{secnum}{RGB}{13,151,225}
\definecolor{ptcbackground}{RGB}{212,237,252}
\definecolor{ptctitle}{RGB}{0,177,235}

\titlecontents{lsection}
  [5.8em]{\sffamily}
  {\color{secnum}\contentslabel{2.3em}\normalcolor}{}
  {\titlerule*[1000pc]{.}\contentspage\\\hspace*{-5.8em}\vspace*{5pt}%
    \color{white}\rule{\dimexpr\textwidth-15.5pt\relax}{1pt}}

\usepackage{hyperref}
\hypersetup{colorlinks,bookmarksopen,bookmarksnumbered,citecolor=rossos,
linkcolor=redy,pdfstartview=FitH,urlcolor=green-go}
\usepackage{slashed}

\definecolor{blus}{cmyk}{1,0.9,0,0.1}
\definecolor{verdes}{cmyk}{0.99,0,0.59,0.65}
\definecolor{rossos}{cmyk}{0,1,1,0.55}
\definecolor{redy}{cmyk}{0,1,1,0.7}
\definecolor{greeny}{cmyk}{0.99,0,0.59,0.98}
\definecolor{green-go}{cmyk}{0.79,0,0.59,0.5}

\usepackage{titlesec}

\newcommand{\beq}{\begin{equation}}
\newcommand{\eeq}{\end{equation}}

\def\hhref#1{\href{http://arxiv.org/abs/#1}{arXiv:#1}} 

 \def\Lag{\mathscr{L}}
 
\newcommand{\tmtextbf}[1]{{\bfseries{#1}}}
\newcommand{\tmtextrm}[1]{{\rmfamily{#1}}}
\newcommand{\bp}{\bar M_P}

\def\be{\begin{equation}}
\def\ee{\end{equation}}
\def\ba{\begin{array} }

\def\bac{\begin{array} {c}}
\def\bacc{\begin{array} {cc}}
\def\baccc{\begin{array} {ccc}}
\def\bacccc{\begin{array} {cccc}}
\def\ea{\end{array}}
\def\bea{\begin{eqnarray}}
\def\eea{\end{eqnarray}}

\definecolor{red}{rgb}{1,0,0}

\def\psl{\hbox{\hbox{${p}$}}\kern-1.9mm{\hbox{${/}$}}}
\def\dsl{\hbox{\hbox{${\partial}$}}\kern-2.2mm{\hbox{${/}$}}}
\def\Dsl{\hbox{\hbox{${D}$}}\kern-2.6mm{\hbox{${/}$}}}

\newcommand{\gappeq}{{\rlap{{\raise}.5ex\text{\ensuremath{>}}}{{\lower}.5ex\text{\ensuremath{\sim}}}}}
\newcommand{\lappeq}{{\rlap{{\raise}.5ex\text{\ensuremath{<}}}{{\lower}.5ex\text{\ensuremath{\sim}}}}}
\newcommand{\I}{\tmtextrm{1{\kern}-.24em l}}

\begin{document}
\topmargin -1.0cm
\oddsidemargin 0.9cm
\evensidemargin -0.5cm

{\vspace{-1cm}}
\begin{center}

\vspace{-1cm}

 {\fontsize{19.4pt}{18pt}\selectfont \tmtextbf{ 
\color{verdes} \hspace{-0.9cm}    \\
(Multi-)Field Inflation and Reheating \\ in Unimodular Quadratic Gravity

 \hspace{-1.6cm}}} {\vspace{.5cm}}\\

\vspace{1.3cm}

{\large{\bf   Alberto Salvio}}

{\em  

\vspace{0.6cm}

Physics Department, University of Rome and INFN Tor Vergata, Italy\\

%
%
%
%
%
%
%
 \vspace{1.5cm}

%
%
%
%
%
}
%
%
\end{center}

%
%
\noindent ---------------------------------------------------------------------------------------------------------------------------------
\begin{center}
{\bf \large Abstract}
\end{center}
\noindent   
A non-perturbative, background-independent and unitary formulation of unimodular quadratic gravity with a general matter sector is investigated and applied to inflation and reheating. This theory  offers an understanding of scale hierarchies, including the observed value of the cosmological constant, through a combination of the multiverse and unimodular ideas, and provides at low energy a complete definition of unimodular gravity  within the effective field theory of quantum gravity. It is explained, at the level of the path integral,  how to go from the defining (Jordan) frame to the Einstein frame, where the effective scalar associated with the square of the Ricci scalar in the action - the scalaron - is explicit and non-minimal couplings are absent. The implications of  unimodularity on the inflationary quantum perturbations are worked out in the Einstein frame. In particular, it is shown that the extra isocurvature mode due to the Weyl-squared term and the scalaron perturbation are suppressed and there are no divergences in the superhorizon limit in the conformal Newtonian gauge. Nevertheless, the scalaron can assist an inflaton and ensure successful reheating. This is illustrated explicitly taking the inflaton mostly along a pseudo-Nambu-Goldstone boson, but with a small non-vanishing component along the scalaron.

\vspace{0.7cm}

\noindent---------------------------------------------------------------------------------------------------------------------------------

%

  
  \newpage 
\tableofcontents

\noindent

\vspace{0.5cm}

\noindent ---------------------------------------------------------------------------------------------------------------------------------

\section{Introduction}\label{Introduction}

The Standard Model (SM) together with Einstein's general relativity describes correctly almost all experiments and observations. However, to do so it also features unexplained huge hierarchies between mass scales: the hierarchy between the Planck scale and the Higgs mass and the hierarchy between the Higgs mass and the scale of the cosmological constant (CC).  

The problem of explaining the huge difference between  the Higgs mass and the Planck scale (the ``Higgs mass hierarchy problem") would be alleviated if, for independent reasons, the gravitational interactions are softened (i.e.~remain weakly coupled) at energies above a scale $\Lambda_G$ no larger than $\sim10^{11}\,$GeV~\cite{Giudice:2014tma,Salvio:2016vxi}.

An explicit realization of such ``softened gravity" can be obtained by adding to the Einstein-Hilbert action all possible terms quadratic in the curvature~\cite{Weinberg:1974tw,Deser:1975nv,Stelle:1976gc,Salvio:2014soa,Barvinsky:2017zlx,Salvio:2017qkx,Salvio:2018crh,Donoghue:2021cza}, which renders the theory renormalizable. The resulting theory, known as quadratic gravity, softens Einstein gravitational interactions at energies larger than $\Lambda_G$, which can be below $10^{11}\,$GeV for appropriate values of the parameters of the theory, and these values can be motivated by inflation and the homogeneity and isotropy of the universe~\cite{Salvio:2019ewf,Salvio:2024joi}.

In Ref.~\cite{Salvio:2024joi} a non-perturbative and background-independent formulation of quadratic gravity was provided. This formulation, based on previous quantization prescriptions of four-derivative theories~\cite{Salvio:2015gsi,Strumia:2017dvt, Salvio:2019wcp} (see also the subsequent work in~\cite{Holdom:2024onr}), preserves physical unitarity~\cite{Salvio:2024joi,Donoghue:2019fcb} and leads to a sufficiently stable theory even for cosmologically large time variations~\cite{Salvio:2019ewf,Gross:2020tph}.

Ref.~\cite{Salvio:2024vfl}, using the results of~\cite{Salvio:2024joi}, provided a corresponding definition of unimodular quadratic gravity: in unimodular  gravity the volume of any region of spacetime is not dynamical (which we refer to as the ``unimodular condition"). This represents a physical,~coordinate-independent, condition. However, it has been known for a long time that the unimodular condition does not change the theory at the classical level and, in unimodular gravity, the CC emerges as an arbitrary integration constant rather than a coefficient in the action  (which the vacuum energy density would contribute to)~\cite{Weinberg:1988cp,Percacci:2017fsy}. Therefore, the unimodular condition allows us to address one aspect of the CC problem (the old cosmological constant problem), which consists in explaining why
the CC is not at least of the same order of magnitude as the largest particle mass scale, although each particle contributes to the vacuum energy density through a term of the order of its mass to the fourth. Since vacuum energy density does not gravitate if the unimodular condition holds, there
is no reason to expect that the CC is at least of the same order of magnitude as the largest particle mass scale.

In Ref.~\cite{Salvio:2024vfl} the new CC problem (why the CC has the observed value) was also addressed, but anthropically, through a multiverse made by different eras in a single big bang, a type of multiverse mentioned before, see e.g.~\cite{Banks:1984cw,Weinberg:2005fh}. 

After inflation it is necessary to have a period of reheating, which sets the beginning of a radiation-dominated phase. 
In both the inflationary and radiation-dominated epochs life is clearly impossible. Indeed, in the inflationary epoch the matter density is effectively absent and the anthropic bound of~\cite{Weinberg:1987dv,Weinberg:1988cp} is not satisfied; in the  radiation-dominated epoch the universe is too hot. As time passes by, the radiation energy density decreases and the temperature drops so that a matter-dominated universe emerges at some point, because the SM features more massive than massless degrees of freedom.
 As the matter density $\rho_M$ also decreases with time eventually the energy density due to the CC, $\rho_{\rm  CC}$, overcomes $\rho_M$ again. In order not to violate the anthropic bound of~\cite{Weinberg:1987dv,Weinberg:1988cp}, $\rho_{\rm  CC}$ should not be much larger than $\rho_M$. On the other hand, Ref.~\cite{Piran:2015yga} pointed out that a CC-dominated universe maximises the probability of life surviving gamma-ray bursts. This, together with the anthropic bound of~\cite{Weinberg:1987dv,Weinberg:1988cp},  explains why today $\rho_{\rm  CC}$  is larger but not much larger than $\rho_M$, without assuming a cosmic coincidence that would not appear plausible, given that $\rho_{\rm  CC}$ and $\rho_M$ vary differently with time. 
Since the old CC problem evaporates in unimodular gravity, this multiverse (multiple universes across time) does not need to feature a complex landscape for the CC, unlike in non-unimodular (standard) gravity.

The typical scales of inflation in quadratic gravity are much larger  than the electroweak scale. So, in order to avoid a large fine-tuning of the Higgs mass, the inflaton should belong to a somewhat hidden sector~\cite{Farina:2013mla,Kannike:2015apa}. In Ref.~\cite{Salvio:2024vfl} the role of the inflaton was played by a single scalar in this hidden sector and  reheating was ensured by introducing several light and weakly coupled scalars, which have sizable couplings to the observed particles~\cite{Salvio:2019wcp}. The mechanism of~\cite{Salvio:2019wcp} requires however tens of thousands of such scalars.  

In this paper we study unimodular quadratic gravity coupled to matter and we study inflation and subsequent phases of the cosmological evolution in unimodular quadratic gravity taking into account all fields that need to be there: all gravitational and SM degrees of freedom. Since quadratic gravity predicts the presence of a gravitational scalar, which has sizable couplings to the SM fields~\cite{Gorbunov:2012ns,Kannike:2015apa}, such an extension, as we will see, also allows us to avoid a huge number of extra light and weakly coupled scalars.   

Another purpose of the present paper is to elucidate how the above-mentioned unimodular version of quadratic gravity can be used to provide a complete definition of unimodular gravity also in the framework of the effective field theory (EFT) of quantum gravity~\cite{Donoghue:1994dn,Donoghue:2017ovt} coupled to generic numbers of scalars, fermions and vectors. To do so we also include such a general matter sector.

Inflation in non-unimodular quadratic gravity was studied in a number of papers\footnote{A completely different scenario for inflation was advocated by Ref.~\cite{Liu:2025nwz}. In this work it was claimed that quadratic gravity predicts different values for the inflationary observables as a result of modified renormalization group equations (RGEs), previously  found by~\cite{Buccio:2024hys}. However, these modified RGEs are  field-parameterisation dependent and gauge dependent~\cite{Salvio:2025cmi,Buccio:2025tci} and therefore the results of Ref.~\cite{Liu:2025nwz} are unreliable.} (see e.g.~\cite{Clunan:2009er,Deruelle:2010kf,Salvio:2014soa,Kannike:2015apa,Ivanov:2016hcm,Salvio:2017xul,Anselmi:2020lpp,Bianchi:2025tyl,Palomares:2026iwt}). In some of these works~\cite{Deruelle:2010kf,Ivanov:2016hcm,Salvio:2017xul,Palomares:2026iwt} it was pointed out that an extra isocurvature mode of gravitational origin is present (which is absent in Einstein gravity).   Neglecting non-minimally coupled scalars and the scalaron, Ref.~\cite{Salvio:2024vfl} found that such an isocurvature mode actually decouples in unimodular quadratic gravity. Another purpose of this paper is to establish whether the same result also holds in the presence of non-minimally coupled scalars and the scalaron (which needs to be there), to establish  physical, i.e.~observable, differences between unimodular and non-unimodular versions of gravity\footnote{Theoretical differences within Einstein gravity, not quadratic gravity, were noted in Refs.~\cite{Eichhorn:2013xr,Bufalo:2015wda}.}. Moreover, in non-unimodular quadratic gravity such an isocurvature mode is associated with the divergence of a 3D scalar in the Newtonian gauge when the superhorizon limit is taken and, therefore, investigating the fate of the isocurvature mode in unimodular quadratic gravity could also shed light on the nature of this divergence.

The paper is organized as follows. In Sec.~\ref{theoryUM} we discuss the non-perturbative and background-independent definition of unimodular quadratic gravity in the presence of a general matter sector. Sec.~\ref{JordantoEinstein} illustrates, at the level of the path integral, how to perform the transition from the Jordan frame to the Einstein frame (where the scalaron is explicit and the Einstein-Hilbert term has its canonical normalization). Sec.~\ref{InfPert}  then considers inflation and the corresponding perturbations, investigating the implications of the unimodular condition in that context. Explicit constructions and reheating are then discussed in Sec.~\ref{Explicit constructions}. The conclusions are provided in Sec.~\ref{Conclusions}.

\section{The theory and the unimodular constraint}\label{theoryUM}
The full classical action  written with renormalized parameters is
\be  S^{\rm ren} = S^{\rm ren}_{\rm gravity}+S^{\rm ren}_{\rm matter}+S^{\rm ren}_{\rm non-minimal}. \label{fullaction}\ee
Let us define these three terms in turn.
\begin{itemize}
\item The gravity part is 
\be S^{\rm ren}_{\rm gravity} = \int d^4x \sqrt{-g}\left( \frac{R^2}{6f_0^2}-\frac{1}{2f_2^2} W^2-\frac{\bp^2}{2} R - \Lambda_0\right)\label{TotAction}, \ee
where $f_0, f_2$ are positive renormalized parameters, $\bp$ is the reduced   renormalized  Planck mass, $\Lambda_0$ is an extra real  finite parameter, $g$ is the determinant of the metric $g_{\mu\nu}$, $R$ is the Ricci scalar and $W^2\equiv W_{\mu\nu\rho\sigma}W^{\mu\nu\rho\sigma}$ is the ``square" of the Weyl tensor\footnote{In our conventions the metric has the mostly minus signature and the Riemann tensor $R_{\mu\nu\,\,\, \sigma}^{\quad \rho}$, the Ricci tensor $R_{\mu\nu}$ 
and $R$ are, respectively, $$R_{\mu\nu\,\,\, \sigma}^{\quad \rho} \equiv \partial_{\mu} \Gamma_{\nu \, \sigma}^{\,\rho}- \partial_{\nu} \Gamma_{\mu \, \sigma}^{\,\rho} +  \Gamma_{\mu \, \tau}^{\,\rho}\Gamma_{\nu \,\sigma }^{\,\tau}- \Gamma_{\nu \, \tau}^{\,\rho}\Gamma_{\mu \,\sigma }^{\,\tau}, \quad R_{\mu\nu} \equiv R_{\rho\mu\,\,\, \nu}^{\quad \rho},\quad R\equiv g^{\mu\nu}R_{\mu\nu},$$
where $\Gamma_{\mu \, \sigma}^{\,\rho}$ is the Levi-Civita connection. The ``square"  $W^2$ then reads
 \be W^2 = R_{\mu\nu\rho\sigma}R^{\mu\nu\rho\sigma} - 2R_{\mu\nu}R^{\mu\nu} + \frac13 R^2. \ee}  $W_{\mu\nu\rho\sigma}$. 
 \item The matter part $S^{\rm ren}_{\rm matter}=\int d^4x \sqrt{-g}\Lag_{\rm matter}^{\rm ren}$ contains an arbitrary number of real scalars $\phi_a$, Weyl fermions $\psi_j$ and vectors $V^A_\mu$ (with field strength $F_{\mu\nu}^A$) and its Lagrangian is given by 
\bea \label{eq:Lmatter}
\Lag^{\rm ren}_{\rm matter} &=&  
- \frac14 F_{\mu\nu}^AF^{A\mu\nu} + \frac{D_\mu \phi_a \, D^\mu \phi_a}{2}  + \bar\psi_j i\slashed{D} \psi_j  - \frac12 (Y^a_{ij} \psi_i\psi_j \phi_a + \hbox{h.c.}) \nonumber\\
&& 
- \mathscr{V} -\frac12 (M_{ij}\psi_i\psi_j+\hbox{h.c.}), \label{Lmatter}
\eea %
with 
\be \mathscr{V} = \frac{m^2_{ab}}{2} \phi_a \phi_b + \frac{A_{abc}}{3!}\phi_a\phi_b\phi_c+ \frac{\lambda_{abcd}}{4!} \phi_a\phi_b\phi_c\phi_d, \label{Vphi}\ee
and all terms are contracted in a gauge-invariant way.
The covariant derivatives are\footnote{The spin-connection $ \omega^{ab}_\mu$ is defined in the  usual way: 
$ \omega^{ab}_\mu = e^a_{\,\, \nu} \partial_\mu e^{b\nu} + e^a_{\,\, \rho}  \Gamma_{\mu \, \sigma}^{\,\rho}  e^{b\sigma}$
and $\gamma_{ab} \equiv \frac14 [\gamma_a, \gamma_b]$. } 
$$D_\mu \phi_a = \partial_\mu \phi_a+ i \theta^A_{ab} V^A_\mu \phi_b \qquad D_\mu\psi_j = \partial_\mu \psi_j + i t^A_{jk}V^A_\mu\psi_k + \frac12 \omega^{ab}_\mu \gamma_{ab}  \psi_j. $$ 
The renormalized gauge couplings are contained in  $\theta^A$ and $t^A$ (the generators of the gauge group in the scalar and fermion representations, respectively), while $Y^a_{ij}$ and $\lambda_{abcd}$ are the renormalized Yukawa  and  quartic couplings, respectively. We have also added general renormalized mass terms and cubic scalar couplings.
 \item Finally, 
 \be S^{\rm ren}_{\rm non-minimal} = \int d^4x \sqrt{-g} \Lag^{\rm ren}_{\rm non-minimal}, \qquad  \Lag^{\rm ren}_{\rm non-minimal} = -\frac12 \xi_{ab} \phi_a\phi_b R \label{Lnonminimal}\ee
represents non-minimal couplings between the $\phi_a$ and $R$ (the $\xi_{ab}$ are the corresponding renormalized parameters). Non-minimal couplings between the scalars and $R$ that are linear in the scalars can be reabsorbed through appropriate shifts of the scalar fields and redefinitions of the parameters.
 \end{itemize}
 
 One can also add boundary terms to the action in~\eqref{fullaction}~\cite{Salvio:2018crh,Salvio:2020axm}, but we will not do so here because they play no role in the subsequent discussion.

In Refs.\footnote{The path integral of Einstein gravity with the unimodular condition is discussed in~\cite{Smolin:2009ti,deLeonArdon:2017qzg}.}~\cite{Salvio:2024joi,Salvio:2024vfl} a non-perturbative definition of quadratic gravity with the unimodular condition was provided through a quantization that guarantees physical unitarity (all probabilities are positive and they sum up to 1) and the consistency of the Euclidean path integral. Including a general matter sector and moving to Lorentzian signature, the generating functional of Green's functions reads
\bea {\cal Z}(J) &=& \int  \, {\cal D}g \, {\cal D}\psi\, \left(\det\frac{\delta f_g}{\delta\xi}\right)\, \delta(f_g) \delta\left(\int d^dx(\sqrt{-g}-\omega)\right)\nonumber \\
&&\times \exp\left(iS  + i\int d^dx (J^{\mu\nu}g_{\mu\nu}+\mathcal{J}\psi)\right), \label{PIEucGF2LU}\eea
where ${\cal D}g$ and ${\cal D}\psi$ are integration measures over the metric  and the matter fields (which we collectively call $\psi$) with the normalization ${\cal Z}(0)=1$, $J= \{J^{\mu\nu},\mathcal{J}\}$ represent the corresponding  external currents,
 $f_g$ plays the role of a gauge-fixing function for all gauge symmetries (including those associated with general changes of coordinate systems), $\det\frac{\delta f_g}{\delta\xi}$ is  the corresponding Faddeev-Popov determinant and $S$ is the classical action written with bare parameters. In~\eqref{PIEucGF2LU} we have considered a generic spacetime dimension $d$.  We are interested in the physical case $d\to4$. The unimodular condition is enforced through the insertion of 
\be \delta\left(\int d^dx(\sqrt{-g}-\omega)\right) \equiv \prod_{x}\delta(\Delta t\Delta V_{d-1}\sqrt{-g(x)}-\Delta V(x)), \label{ConsUni}  \ee 
where $\Delta t$ is the time element, $\Delta V(x)\equiv \Delta t\Delta V_{d-1}\omega(x)$ is a fixed volume element at Lorentzian spacetime point $x$ and 
$\omega$
corresponds to a  fixed non-dynamical volume form. 

It is important to note that $\Delta t\Delta V_{d-1}\sqrt{-g} = \Delta V$ is a physical (coordinate-independent) condition. Therefore, in this formulation of unimodular gravity general covariance is preserved. Note that, nevertheless,~\eqref{ConsUni} implies that  any contribution to the vacuum energy density is unphysical as it cancels in~\eqref{PIEucGF2LU} and therefore cannot contribute to the observed cosmological constant. 
 The unimodular condition can be viewed as a constraint and can be equivalently imposed introducing a Lagrange multiplier $l$ because the following formula holds:
 \bea  \delta\left(\int d^dx(\sqrt{-g}-\omega)\right)=\int \left(\prod_{x} \frac{dl(x)}{2\pi}\right) \times  \exp\left(i\int d^dx \, l(x)(\sqrt{-g(x)}-\omega(x))\right). \label{RdeltaUG}\eea
 
 While mathematical consistency requires the presence of the $W^2$ term, it is important to note that for sufficiently small energies that term is negligible and the present formulation of unimodular quadratic gravity also provides us with a formulation of the unimodular EFT of quantum gravity coupled to generic numbers of scalars, fermions and vectors.
 
\section{From the Jordan to the Einstein frame in the path integral}\label{JordantoEinstein}

The theory defined in Sec.~\ref{theoryUM} is given in the Jordan frame (where the $R^2$ term and the non-minimal couplings~\eqref{Lnonminimal} are explicit). It is however possible to perform a manipulation and a change of integration variables in the path integral to trade the $R^2$ term  and the non-minimal couplings for an additional scalar (the ``scalaron") and a non-canonical action. 

The first step is to consider a path integral over a scalar field $\chi$
\be \int {\cal D}\chi  \exp\left(i\beta\int d^dx \sqrt{-g} \,   \left(R-\frac{\chi}{4\beta}\right)^2 \right), \label{PIchi}\ee
where $\beta$ is the bare parameter corresponding to $-1/(6f_0^2)$ (it is minus the coefficient of the $R^2$ term in $S$). The path integral in~\eqref{PIchi} is given by an ultralocal determinant (of the form $\prod_{x} \mathscr{F}(x)$) that equals one in dimensional regularization~\cite{Salvio:2025cmi}, which can be adopted in perturbative applications like those of this paper. We can therefore insert~\eqref{PIchi} in the integrand of the path integral of the full theory.
Doing so eliminates the $R^2$ term but introduces the new scalar $\chi$ with action 
\be S_\chi=\int d^dx\sqrt{-g}\left(\frac{\chi^2}{16\beta}-\frac12 \chi R\right) \ee 
The second term in the integrand above together with the other terms proportional to $R$ already present in the Lagrangian can be collectively called $-\sqrt{-g}w R/2$ and we perform the change of variable from $\chi$ to $w$, which is simply a shift of $\chi$ with unit Jacobian. 

The variable $w$ acquires both signs on the path integration domain because the path integration domain of  the real field $\chi$ in~\eqref{PIchi} is not restricted. We will focus now on the part of the path integral that satisfies $w>0$. This will be sufficient for our purposes because we will use the path integral only at tree level  and a non-positive value of $w$ results in a negative Newton constant (we will describe however the part of the path integral with $w<0$ below in a footnote). The non-minimal coupling   $-w R/2$ can then be removed through another change in the path integration variables, 
\be g_{\mu\nu} \rightarrow \frac{M_P^2}{w}g_{\mu\nu} , 
\qquad  \psi_j \rightarrow \left(\frac{w}{M_P^2}\right)^{3/4}  \psi_j, \qquad V_\mu^A \rightarrow  V_\mu^A. \label{ConfTransf}\ee
 where $M_P$ is the reduced  bare Planck mass. This change of variables also produces ultralocal determinants, which feature unit Jacobians in dimensional regularization. 
 
 Finally, we also perform the change of variable $\zeta \equiv\sqrt{6w}$, which also leaves the measure invariant in dimensional regularization. Note that this change of variable is well defined in the part of the path integral that is considered here, $w>0$.
 
 After all these manipulations the generating functional of Green's functions including insertions of the scalar $\zeta$ (the ``scalaron") can be written as a  functional like the one in~\eqref{PIEucGF2LU}, but with 
an extra path integration variable $\zeta$, one extra external current for $\zeta$, an  
action that, after renormalization, reads (modulo boundary terms) 
\bea  S^{\rm ren}_{\rm gravity}  &=& \int d^dx\sqrt{-g}\left(  - \frac{W^2}{2 f_2^2}-\frac{\bp^2}{2} R\right), \qquad S^{\rm ren}_{\rm non-minimal} =0, \label{LgravityE} \\
S^{\rm ren}_{\rm matter} &=&  
\int d^dx\sqrt{-g}\left( - \frac14 F_{\mu\nu}^AF^{A\mu\nu} + \bar\psi_j i\slashed{D} \psi_j  - \frac{\sqrt{6}\bp}{2 \zeta} (Y^a_{ij} \psi_i\psi_j \phi_a + \hbox{h.c.})-\frac{\sqrt{6}\bp}{2 \zeta}  (M_{ij}\psi_i\psi_j+\hbox{h.c.}) \right. \nonumber\\
&&\left.+\frac{6\bp^2}{\zeta^2} \, \frac{D_\mu \phi_a \, D^\mu \phi_a  + \partial_\mu\,  \zeta \partial^\mu\zeta}{2} -  U\right), \label{Srenma}
\eea
where
\be U \equiv \frac{36 \bp^4}{\zeta^4}\left[\mathscr{V}+\Lambda_0 +\frac{3f_0^2}{8} \left(\frac{\zeta^2}{6} - \bp^2 - \xi_{ab}\phi_a\phi_b\right)^2\right], \label{Udef}\ee
and the unimodular condition is now implemented by the following functional Dirac delta in the integrand of the path integral
\be \prod_{x}\delta\left(\Delta t\Delta V_{d-1}\left(\frac{6M_P^2}{\zeta^2}\right)^2\sqrt{-g}-\Delta V\right), \label{FunDirDel}\ee 
which results in the following restriction on the path integration over the metrics
\be \left(\frac{6M_P^2}{\zeta^2}\right)^4g = - \omega^2.\label{uniCondg} \ee 
This new set of field variables is collectively called the Einstein frame\footnote{The part of the path integral with $w<0$ can be determined by writing $w=-|w|$, performing the field redefinition in~\eqref{ConfTransf}, but with $w$ substituted with $|w|$, and defining $\zeta\equiv\sqrt{6|w|}$. The resulting part of the path integral is like that for $w>0$, but with the kinetic term of $\zeta$, the Einstein-Hilbert term and the bare coefficients of the non-minimal couplings  with opposite sign.}. 

The Einstein-frame unimodular condition $\Delta t\Delta V_{d-1}\left(6M_P^2/\zeta^2\right)^2\sqrt{-g} = \Delta V$ is again, like the one in the Jordan frame, a physical (coordinate-independent) condition. Therefore, also in the Einstein frame general covariance is preserved.

Note that in the Einstein frame the scalars feature a non-trivial field metric. Indeed, the scalar gauge-kinetic terms in~\eqref{Srenma} can be rewritten as follows:
\be 
\int d^dx\sqrt{-g}\left(\frac{K_{ij} }{2}D_\mu \phi^iD^\mu \phi^j \right),\ee
where, for notational simplicity,  we have introduced a new set of fields $\phi^i$ with the index $i$ running over the possible values of the index $a$ plus $\zeta$, i.e.~$\phi^i=\{\phi_a, \zeta\}$ and $D_\mu\zeta = \partial_\mu\zeta$. Also, with this notation the field metric reads 
 \be K_{ij} =  \frac{6\bp^2}{\zeta^2} \delta_{ij}. \label{KijRen}\ee

\section{Inflation and inflationary perturbations}
\label{InfPert}

Let us now turn to inflation. 
As anticipated, in the following discussion we  adopt  the tree-level approximation.  Indeed, this approximation is commonly used in the literature on inflation and is usually more than enough to have precise predictions. Moreover, we use the Einstein frame, where the physical interpretation is more transparent.

In this section we consider $d\to4$ and a Friedmann-Lema\^itre-Robertson-Walker (FLRW) metric
\be ds^2 = dt^2 -a(t)^2 \left[dr^2+r^2(d\theta^2 +\sin^2\theta d\phi^2)\right],  \ee
 where $a$ is the scale factor. Here we neglected  the spatial curvature parameter as  the corresponding contribution to the background field equations decreases extremely fast as the universe expands exponentially.

For the following analysis of the inflationary perturbations it is convenient to introduce the conformal time $u$ defined as usual  by
\be u= \int_{t^*}^t \frac{dt'}{a(t')}, \ee
where $t^*$ is some reference time. We choose $t^* \rightarrow \infty$. In terms of $u$ the FLRW metric  is
  \be ds^2 = a(u)^2\left(du^2 -\delta_{ij}dx^idx^j\right).  \ee
  
  The unimodular condition does not change the classical theory so the background field equations read (setting all fields to zero but the metric and the scalar fields)
  \bea {\cal H}^2&=&\frac{K_{ij} \phi'^i \phi'^j/2+a^2U}{3 \bp^2} ,\label{EOM1c} \\ 
{\cal H}^2-{\cal H}'&=& \frac{K_{ij} \phi'^i \phi'^j}{ 2\bp^2}, \label{EOM2c} \\ 
0&=& \phi''^i +\gamma^i_{jk} \phi'^j \phi'^k +2{\cal H} \phi'^i+a^2U^{,i},\eea
 where ${\cal H} \equiv a'/a\equiv aH$ and a prime denotes a derivative with respect to $u$, while a dot is a derivative with respect to $t$. Also,  for a generic function $F$ of the scalar fields, we defined $F_{,i}\equiv \partial F/\partial \phi^i$ and $\gamma^i_{jk}$ is the affine connection in the scalar field space:
 \be \gamma^i_{jk}\equiv \frac{K^{il}}{2}\left(K_{lj,k}+K_{lk,j}-K_{jk,l}\right) \ee
 and $K^{ij}$ denotes the inverse of the field metric (which is used to raise and lower the scalar indices $i,j,k, ...$); e.g.~$F^{,i}\equiv K^{ij}F_{,j}$.
 
 In the formulation of unimodular gravity we are adopting general covariance is maintained both in the Jordan and Einstein frames. Then we can use standard gauges. We choose the conformal Newtonian gauge: the metric describing the small perturbations around the FLRW spacetime is 
\be ds^2= a(u)^2\left\{ (1+2\Phi(u, \vec{x})) du^2-\left[(1-2\Psi(u, \vec{x})) \delta_{ij}+h_{ij}(u, \vec{x})\right]dx^idx^j  - 2 V_i(u, \vec{x}) du dx^i \right\}\label{dsPert} 
\ee
where the vector perturbations $V_i$ and the tensor perturbations $h_{ij}$ obey
\be \partial_iV_i=0   \qquad h_{ij}=h_{ji},  \qquad h_{ii} =0, \qquad \partial_ih_{ij}=0. \label{Cond}\ee
Sometimes the Newtonian gauge is defined for the scalar perturbations $\Phi$ and $\Psi$ only,  like in~\cite{Weinberg:2008zzc}. Here we consider a generalization, which also includes $V_i$ and $h_{ij}$.   Moreover, we decompose the 4D scalar fields $\phi^i(u, \vec{x})$  into the background fields  $ \phi^i(u)$, which are only time-dependent, plus the fluctuations $\varphi^i(u, \vec{x})$,
\be \phi^i(u, \vec{x}) \rightarrow \phi^i(u) + \varphi^i(u, \vec{x}). \ee 

Now, since $\Psi$, $\Phi$, $V_i$ and $h_{ij}$ are quantum fields, but the unimodular condition (in the Einstein frame) imposes~\eqref{uniCondg}, with $\omega$ being a fixed ($c$-number) volume form, the quantity on the left-hand side of~\eqref{uniCondg} is  reduced to a $c$-number function in the unimodular theory. Therefore, we must impose that any contribution to the left-hand side of~\eqref{uniCondg} coming from the quantum fields  vanishes. Working at the linear level in the perturbations,~\eqref{uniCondg} becomes at tree level 
\be -\omega^2=\left(\frac{6\bp^2}{\zeta^2}\right)^4g =-a^8\left(\frac{6\bp^2}{\bar\zeta^2}\right)^4\left(1+2\Phi-6\Psi-8\frac{\delta\zeta}{\bar\zeta}\right)  \ee 
where $\bar\zeta$ is the background (generically time-dependent) value of $\zeta$ and the traceless condition $h_{ii} = 0$ was used. So we obtain the constraint
 \be \boxed{\Phi =3\Psi+4\frac{\delta\zeta}{\bar\zeta}} \label{UGconstrI}\ee 
 in the unimodular theory. In the path-integral language,~\eqref{UGconstrI} is imposed on the path-integration variables by the functional Dirac delta in~\eqref{FunDirDel}, having chosen a coordinate system where $\omega=a^4\left(6\bp^2/\bar\zeta^2\right)^2$: indeed, $\omega$ does transform (like $\sqrt{-g}$) under general coordinate transformations with a well-known spacetime-dependent factor.

Now, let us look at the quadratic action  for the pure 3D scalar perturbations, $S^{(S)}$. 
One finds that $S^{(S)}$ is given by the sum of the $W^2$ contribution, $S^{(S)}_W$, and the contribution $S^{(S)}_{ES}$ coming from the Einstein-Hilbert term and the 4D scalars. Using the functional Dirac delta that imposes~\eqref{UGconstrI} one can path integrate over $\Phi$ and  the actions $S^{(S)}_W$ and $S^{(S)}_{ES}$ reduce to
\bea S^{(S)}_W &=& -\frac{32}{3f_2^2}\int d^4 x \left[\vec{\nabla}^2\left(\Psi+\frac{\delta\zeta}{\bar\zeta}\right) \right]^2, \label{SW} \\ 
S^{(S)}_{ES} &=&\int d^4 x\frac{a^2}{2}  \left\{\bp^2\left[-6 \Psi'^2 -12 {\cal H} \left(3\Psi+4\frac{\delta\zeta}{\bar\zeta}\right) \Psi' +4 \Psi \vec{\nabla}^2 \left(3\Psi+4\frac{\delta\zeta}{\bar\zeta}\right) \right.\right. \nonumber  \\ 
&&\hspace{-1.3cm}\left. \left. -2 \Psi \vec{\nabla}^2 \Psi - 2 \left( {\cal H}'+2{\cal H}^2 \right)  \left(3\Psi+4\frac{\delta\zeta}{\bar\zeta}\right)^2 \right]+K_{ij} \left(\varphi'^i\varphi'^j +\varphi^i\vec{\nabla}^2\varphi^j \right)-a^2 U_{,i,j}\varphi^i\varphi^j\right\},  \label{SEH}  \eea
 where we took the pure de Sitter limit. The phenomenologically interesting regime is the superhorizon limit, $u\rightarrow 0^-$, when $a\rightarrow+\infty$. Since ${\cal H}'+2{\cal H}^2$ diverges like $1/u^2$ in this limit, the field equations of the scalar perturbations $\varphi^i$, which contain  $\delta\zeta$, derived from $S^{(S)}_{ES}$ in~\eqref{SEH} imply 
 \be \Psi \overset{u\rightarrow 0^-}{\to}  - \frac{4\delta\zeta}{3\bar\zeta}. \label{superhPsi}\ee

Besides the field equations that can be derived from $S^{(S)}$ by varying with respect to the scalar perturbations $\Psi$ and $\varphi^i$, there are also other field equations involving these scalar perturbations that can be obtained by varying the full action with respect to the tensor and vector perturbations, $h_{ij}$ and $V_i$. These equations represent the $ij$ and $0i$ components of the Einstein equations. In particular the $ij$ component~\cite{Deruelle:2010kf}, together with~\eqref{superhPsi},  implies 
\be \Psi \overset{u\rightarrow 0^-}{\to} 0 \label{superhPsi2}\ee
and therefore also
\be \delta\zeta \overset{u\rightarrow 0^-}{\to} 0, \label{superhzeta2}\ee
which tells us that the scalaron perturbation is suppressed in the superhorizon limit. When the scalaron is inactive because the $\zeta$-direction in the potential in~\eqref{Udef} is much steeper than other scalar directions (because $f_0^2$ is much larger than other parameters in $\mathscr{V}$) effectively $\zeta=\sqrt{6}\sqrt{\bp^2+\xi_{ab}\phi_a\phi_b}$. In this case also the perturbation of a non-minimally coupled inflaton is generically suppressed in the superhorizon limit.

This implies that the curvature perturbation $\mathcal{R}$, which, in the Newtonian gauge, reads
\be{\cal R} = -\Psi-{\cal H} \frac{K_{ij}\phi'^i\varphi^j}{K_{lm}\phi'^l\phi'^m}, \label{Rmulti}\ee 
remains finite in the superhorizon limit  and then the extra isocurvature mode
\be B = -\frac1{\mathcal{H}} \mathcal{R} -\frac1{\mathcal{H}} \Psi\ee
 present in quadratic gravity~\cite{Ivanov:2016hcm,Salvio:2017xul,Salvio:2020axm}  generally decouples in unimodular quadratic gravity. The fact that $\Psi$ has a finite superhorizon limit in unimodular quadratic gravity is interesting also because a divergent behavior of $\Psi$ in the superhorizon limit in non-unimodular quadratic gravity (and its meaning) has been discussed in several papers~\cite{Deruelle:2010kf,Ivanov:2016hcm,Salvio:2017xul,Palomares:2026iwt}.

When $H\ll f_2 \bp$ the $W^2$ term in the Lagrangian can be  neglected~\cite{Salvio:2017xul,deMagistris:2026zya} and one recovers the leading EFT of (multi-)field inflation in the derivative expansion. This EFT includes the scalaron if $H\gg f_0 \bp$. Therefore, this construction also allows us to define the unimodular EFT of (multi-)field inflation by taking the limit $H/(f_2 \bp)\to 0$.

\section{Explicit constructions}\label{Explicit constructions}

Although the scalaron perturbation is suppressed in the superhorizon limit, $\zeta$ can still play a role in inflation.
 Indeed, we know that classical physics is unaffected by the unimodular condition and therefore $\zeta$ can be active in the time evolution of the background fields.

\subsection{Scalaron-assisted minimally coupled inflation and reheating}

This situation allows us to consider a multi-field setup,  where inflation is mostly along the direction of a minimally coupled scalar $\phi$ in field space, but a very small component along the scalaron direction allows successful reheating. This is because a sufficiently small component along the scalaron does not alter the inflationary predictions, the perturbation of a minimally coupled scalar is not suppressed in the superhorizon limit by the unimodular condition and  very small but non-vanishing oscillations of the scalaron around the minimum of $U$ can reheat the universe~\cite{Gorbunov:2012ns,Kannike:2015apa} as we show  below in a specific example. We refer to this scenario as scalaron-assisted minimally coupled inflation. In the following discussion we present an explicit construction. 

\subsection{The natural-inflation case}

A candidate for $\phi$ that satisfies all properties discussed in this section and in the introduction is a pseudo-Nambu-Goldstone boson (PNGB)~\cite{Freese:1990rb}:
\begin{itemize}
 \item The approximate flatness of the inflationary potential is guaranteed by Goldstone's theorem making inflation a natural phenomenon (for this reason this possibility is also known as natural inflation). 
 \item Such a field can emerge from a hidden sector, so one can avoid a large fine-tuning of the Higgs mass. In fact, in Refs.~\cite{Salvio:2021lka,Racioppi:2024zva} this hidden sector was explicitly constructed and identified with  a  hidden version of QCD with a confinement scale $f$ around the Planck scale and three flavors of fermions (called tilde-quarks). We assume this embedding.
 \item In quadratic gravity the non-minimal coupling between $\phi$ and $R$ can essentially be set to zero. Indeed, quantum corrections do not induce a sizable value for this quantity~\cite{Salvio:2022mld}. 
 \end{itemize}

The strong dynamics of the QCD-like theory in the hidden sector generates a potential of $\phi$: 
 \be V(\phi) = \Lambda^4 \left(1+\cos\left(\frac{\phi}{f}\right)\right), \label{VInf}\ee
which should be added to the Jordan-frame potential $\mathscr{V}$. Here $\Lambda$ is an energy scale much smaller than $\bp$ and whose smallness is enforced by the smallness of the tilde-quark masses.

\begin{figure}[t]
\begin{center}
 \includegraphics[scale=0.54]{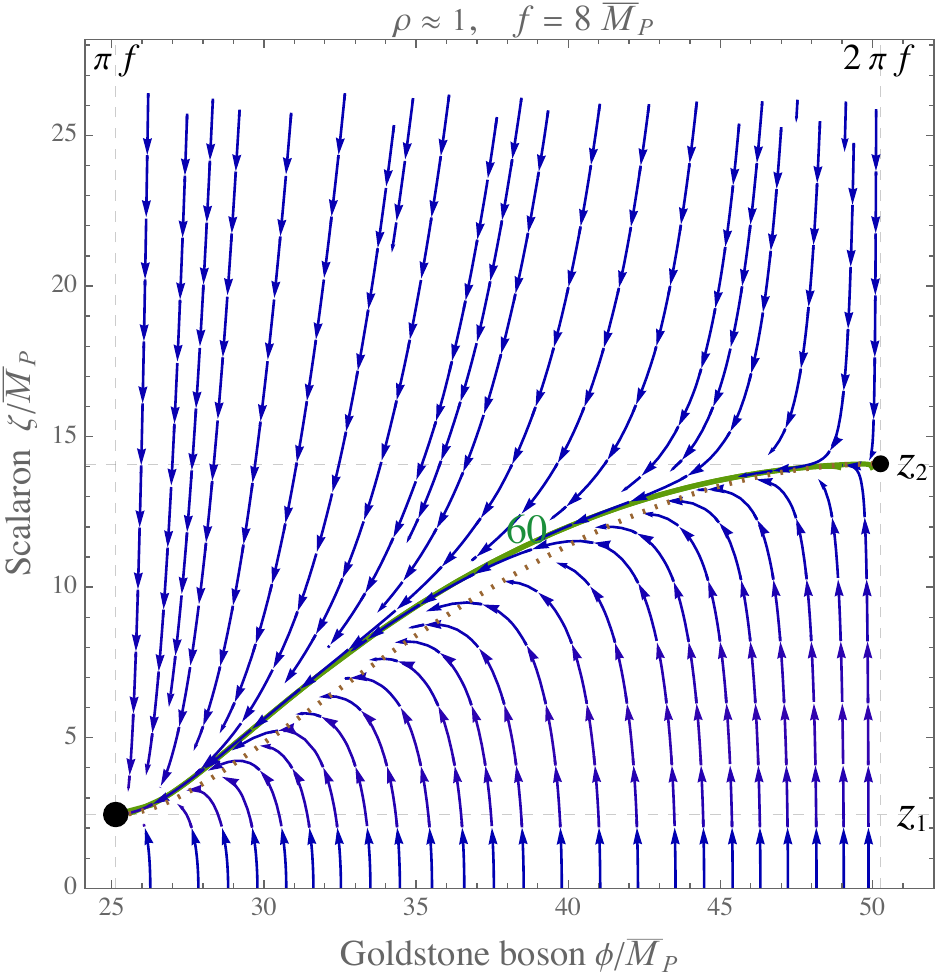}  
\hspace{0.3cm}  
\includegraphics[scale=0.54]{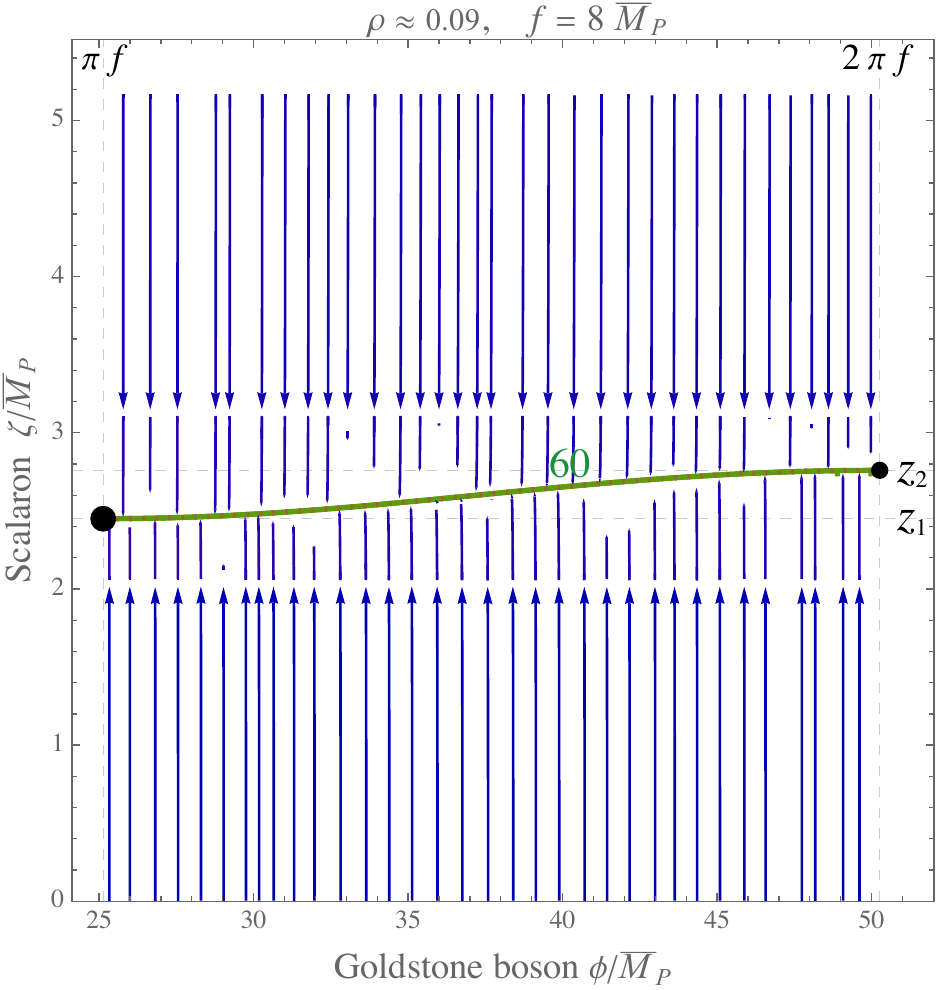} 
 \end{center}

   \caption{\em 
   The inflationary paths in the scalaron-assisted natural inflation.  
   The green solid line indicates the inflationary attractor, while the brown dotted line represents Eq.~(\ref{stz}). In the plot on the right the two lines essentially coincide. The region close to the attractor corresponding to about 60 e-folds before the end of inflation is located where the corresponding green number appears. The left (big) dot represents the global minimum of the potential, $\{\pi f, z_1\}$, while the right (smaller) dot represents the saddle point $\{2\pi f, z_2\}$. 
   }
\label{attractor}
\end{figure}

With the inflaton path mostly along $\phi$, which is realized for 
\be \rho\equiv \frac{\Lambda^2}{\sqrt{6}f_0\bp^2}\ll 1, \label{rhodef} \ee 
 one has an inflationary attractor that can be described very well in the Einstein frame by the solution of 
\be \frac{\partial U}{\partial \zeta} =0, \ee  
namely
 \be \zeta(\phi) = \sqrt{6 \bp^2+\frac{16 V(\phi )}{f_0^2\bp^2}} = \sqrt{6}\bp\sqrt{1+16\rho^2 \left(1+\cos\left(\frac{\phi}{f}\right)\right)}. \label{stz}\ee 
The convergence of the inflationary attractor to~\eqref{stz} when $\rho$ is decreased is illustrated in Fig.~\ref{attractor}, which was realized using the well-known formalism of slow-roll multi-field inflation~\cite{Sasaki:1995aw,Chiba:2008rp,Kaiser:2012ak,Salvio:2021lka}. The quantities $\{\pi f, z_1\equiv\zeta(\pi f)\}$ and $\{2\pi f, z_2\equiv\zeta(2\pi f)\}$ are respectively the point of global minimum (which is also the only minimum) and a saddle point of $U$. Fig.~\ref{attractor} shows that it is enough to have $\rho\sim 10^{-1}$ to have inflation mostly along $\phi$. The value of $f$ quoted in that figure can lead to predictions in agreement with the observations reported by the Planck and BICEP/Keck collaborations~\cite{Ade:2015lrj,BICEP:2021xfz} in quadratic gravity~\cite{Salvio:2022mld}. Indeed, the unimodular condition, as we have seen, does not affect the tensor perturbations and the value of the tensor-to-scalar ratio  $r$ in non-unimodular quadratic gravity is (power spectra are computed at horizon exit)~\cite{Salvio:2017xul}
\be r =\frac{r_E}{1+2H^2/M_2^2}, \label{rrE} \ee 
where $H$ is the inflationary Hubble rate,  $M_2\equiv f_2\bp/\sqrt2$, and $r_E$ is the value of the tensor-to-scalar ratio for $M_2\gg H$.  Moreover, looking at the definition of $\rho$ in~\eqref{rhodef} and at the general expression of $U$ in~\eqref{Udef} it is clear that, when $\rho$ is small, the perturbations  along $\zeta$ are suppressed compared to those along $\phi$ by a factor $\rho^2$ even in non-unimodular gravity. Working in the leading slow-roll approximation it is therefore sufficient to set $\rho$ to a value of order $10^{-2}$ to have negligible scalaron corrections  in the predictions for the inflationary observables, such as $r$ and the scalar spectral index  $n_s$. So,~\eqref{rrE} tells us that it is sufficient to set  $M_2$ slightly below $H$ to solve a well-known observational problem of natural inflation, too large a value of $r_E$~\cite{Ferreira:2018nav,Salvio:2023cry}.

However,~\eqref{stz} shows that a small $\rho$ still leads to oscillations of $\zeta$ around its minimum value, $z_1$, of amplitude $\zeta-z_1 \sim 16\sqrt{6}\rho^2\bp$ and this allows for an efficient energy transfer from the inflaton to  the SM particles even if $\rho\sim 10^{-2}$ or somewhat below. Indeed, $\zeta$ couples to the SM field at least through a term in the Lagrangian density of the form 
\be \frac{1}{\bp}\, (\zeta-z_1)\,\partial_\mu \mathscr{D}^\mu, \label{zetDil}  \ee
where $\mathscr{D}_\mu$ is the dilatation current, and $\partial_\mu \mathscr{D}^\mu$ is not zero but sourced by the beta functions of the SM couplings~\cite{Gorbunov:2012ns,Kannike:2015apa}. For the hidden sector constructed in Ref.~\cite{Salvio:2021lka}, this energy transfer continues until all energy density stored in the inflatons is transferred to SM particles because there are no particles in the hidden sector that are lighter than $\phi$ and have a sizable coupling to $\phi$. 
  Moreover, preheating should be suppressed in such a hidden sector because the tilde-quarks have masses that are very small in Planck units and so the interactions between the PNGB and the heavier degrees of freedom in the PNGB sector are highly suppressed.

The coupling~\eqref{zetDil} alone is therefore able to reheat the universe through perturbative decays of $\zeta-z_1$ up to a temperature of order at least $10^7$\,GeV~\cite{Gorbunov:2012ns,Kannike:2015apa}.


\section{Conclusions}\label{Conclusions}

In this paper we have investigated the key implications of the unimodular condition in a non-perturbative, background-independent and unitary formulation of quadratic gravity with a general matter sector. The focus was on inflation and reheating, taking into account the presence of the scalaron (which needs to be there in quadratic gravity) and a general set of scalars, including possible non-minimally coupled ones.

We have provided the general definition of the theory in the presence of an arbitrary matter sector through the insertion in the path integral of a functional Dirac delta enforcing the unimodular condition. This, among other things, set the stage for the transition from the Jordan to the Einstein frame at the level of the path integral, which revealed the form of the unimodular condition in the Einstein frame. 

For energy and curvature scales much smaller than $M_2$, the $W^2$ term is negligible and the present formulation of unimodular quadratic gravity also provides us with a formulation of the unimodular EFT of quantum gravity coupled to generic numbers of scalars, fermions and vectors. During inflation one obtains such an effective description in terms of the unimodular EFT of gravity when $H\ll M_2$~\cite{Salvio:2017xul,deMagistris:2026zya}.

We have derived the general implications of the unimodular condition on the quantum inflationary perturbations in the Einstein frame, where the physical interpretation is more transparent. These implications were obtained by using the functional Dirac delta in the path integral, which leads to a constraint on the quantum perturbations. The constraint in turn implies that the 3D scalar $\Psi$ and the scalaron perturbation are suppressed and there are no divergences in the superhorizon limit in the conformal Newtonian gauge. As a result the extra isocurvature mode $B$, which is present in non-unimodular quadratic gravity, generally decouples in the superhorizon limit.

Although the scalaron perturbation is suppressed in this limit, the scalaron can assist a minimally coupled inflaton and lead to successful reheating. 
A new key advantage is that, unlike in~\cite{Salvio:2024vfl}, where the scalaron and non-minimally coupled scalars were not considered, it is not necessary to introduce a huge number of  light weakly-coupled scalar fields, which have
sizable couplings to the observed particles. The scalaron-assisted minimally coupled inflation is enough to efficiently reheat the universe.

A concrete model, which implements explicitly this new mechanism, was presented: the inflaton in this model is mostly along a PNGB direction in field space, but with a small non-vanishing component along the scalaron. The PNGB comes from a hidden strongly coupled sector where the other degrees of freedom cannot absorb a significant amount of the inflaton energy density, which is then transferred by the scalaron to the SM particles via an anomalous dilatation current.

It is interesting to note that this explicit model can be made classically scale invariant along the lines of Ref.~\cite{Ahmad-Cutrona-Salvio}. Indeed, classical scale invariance can potentially provide an explanation for mass hierarchies~\cite{Gildener:1976ih}, such as the one between the Higgs mass and the Planck scale.

\subsubsection*{Acknowledgments}
I thank Archit Vidyarthi for collaboration in the first phases of the project.

 \vspace{1cm}
\footnotesize
\begin{multicols}{2}

\end{multicols}

\end{document}